\PassOptionsToPackage{section}{placeins}
\documentclass[11pt]{LMA}

\usepackage{booktabs}
\usepackage{xcolor}
\allowdisplaybreaks
\titleformat{\subsubsection}{\itshape}{\thesubsubsection:}{0.5em}{} 

\usepackage{array} 
\usepackage{enumitem}

\providecommand{\Tr}{}\renewcommand{\Tr}{\mathrm{Tr}}
\providecommand{\one}{}\renewcommand{\one}{\mathbb{1}}
\providecommand{\ket}{}\renewcommand{\ket}[1]{|#1\rangle}
\providecommand{\bra}{}\renewcommand{\bra}[1]{\langle #1|} 
\providecommand{\ketbra}{}\renewcommand{\ketbra}[2]{|#1\rangle\langle #2|} 
\providecommand{\rin}{}\renewcommand{\rin}{\rho_{\rm in}} 
\providecommand{\Ix}{}\renewcommand{\Ix}{\mathcal{I}_x}
\providecommand{\Choi}{}\renewcommand{\Choi}{\widetilde{\mathcal{I}}_x} 
\providecommand{\up}{}\renewcommand{\up}{{\uparrow}}
\providecommand{\dn}{}\renewcommand{\dn}{{\downarrow}}

\numberwithin{equation}{section}
\numberwithin{table}{section}
\numberwithin{figure}{section}

\begin{document}

\title{Entanglement monogamy in the quantum process tomography of $e^+e^-\to\tau^+\tau^-$} 

\author[a]{Clelia Altomonte
\thanks{clelia.altomonte@kbfi.ee}
}

\author[a]{Kristjan Kannike
\thanks{kristjan.kannike@cern.ch}
}

\author[a]{Niko Koivunen
\thanks{niko.koivunen@kbfi.ee}
}

\author[a,b]{Luca Marzola
\thanks{luca.marzola@cern.ch}
}

\author[a]{Daniele Rizzo
\thanks{daniele.rizzo@kbfi.ee}
}

\affil[a]{\KBFI}

\affil[b]{Institute of Computer Science, University of Tartu, Narva mnt 18,  51009 Tartu, Estonia}

\date{\today}
\maketitle

\begin{abstract}
\noindent
A scattering process maps the spin state of the incoming particles to that of the outgoing ones, and its Choi matrix turns this map into a
quantum state whose entanglement can be studied. For $e^+e^-\to\tau^+\tau^-$ at fixed scattering angle the conservation of the electron
chirality makes it a pure state of three qubits, one for the beams and one for each $\tau$ lepton, and the monogamy of entanglement yields an exact sum
rule, $(2\mathcal N_{\rm in|out})^2+\mathcal C^2+|\vec B|^2=1+\mathcal C_{e,\tau^+}^2$, which relates the entanglement between the beam
and the $\tau$ spins, the concurrence of the $\tau$ pair produced by unpolarized beams and its polarization, up to the small concurrence $\mathcal C_{e,\tau^+}$ between the beams and a single $\tau$ lepton. The rule is a complete
complementarity relation for the process, and reduces to
$(2\mathcal N_{\rm in|out})^2+\mathcal C^2=1$ in quantum electrodynamics: the more the dynamics entangles the $\tau$ pair, the less the
output remembers the beam helicity. The entanglement shared by the three qubits is what polarized beams can add to that of the $\tau$
pair, and in quantum electrodynamics the pair then becomes maximally entangled at every angle.  New interactions that break the electron chirality open further input states, and a witness built from the
rule is linear in the coefficient of the scalar four-lepton operator, whereas the unpolarized rate depends on it only quadratically.
\end{abstract}

\vspace{-\baselineskip}
{\setcounter{tocdepth}{2}\small\tableofcontents}
\newpage

\section{Introduction}
\label{sec:intro}

The entanglement generated in scattering processes has been studied from several points of view. In elastic scattering the spin spaces
before and after the collision coincide, the $S$-matrix acts as a two-qubit gate, and its entangling power~\cite{Zanardi:2000} has been
related to emergent spin--flavor symmetries of low-energy baryon interactions~\cite{Beane:2019,Low:2021}. It has been conjectured that the couplings of tree-level quantum electrodynamics (QED), and the value of the weak mixing angle, follow
from requiring maximal entanglement in the final states~\cite{CerveraLierta:2017}. Our results do not support the part of this conjecture that concerns the weak mixing angle
(Section~\ref{sec:ccr}). The conditions for entanglement generation have been determined for all tree-level QED $2\to2$
processes~\cite{Fedida:2023}. Complete
complementarity relations have been applied to the final states of Bhabha scattering~\cite{Blasone:2024}, and QED scattering at fixed
momenta has been described as an outcome of a quantum instrument with a single Kraus operator, with emphasis on the concurrence of the
output states~\cite{Blasone:2026}. At colliders, the entanglement and the Bell nonlocality of the final states have been studied
extensively~\cite{Barr:2024djo}, including the $\tau$ pairs produced in $e^+e^-$ collisions~\cite{Ehataht:2023zzt} and the tripartite
entanglement of three-body final states~\cite{Sakurai:2023nsc}. 

In these studies the object is either the $S$-matrix of an elastic process, which acts as a gate on a fixed spin space, or the final state
produced by a given initial state. When the incoming and the outgoing particles differ, a complementary question is how the process acts
on all the initial states at once, and in particular which features of the initial spin state it transmits to the final one. The
answer is contained in the quantum channel that maps the spins of the incoming particles to those of the outgoing ones, which can be
reconstructed with quantum process tomography by repeating the state tomography for a complete set of beam polarizations~\cite{ABEHS}. The same tomographic approach, applied to the helicity density matrix of the $Z$ boson in $e^+e^-\to ZH$, has been used to constrain the Higgs boson self-coupling and the $hZZ$ anomalous couplings~\cite{Altomonte:2026pay}. In
a companion paper~\cite{Altomonte:2026dee} we have applied this method to $e^+e^-\to\tau^+\tau^-$ and computed the Choi matrix of the process in the
Standard Model (SM) and in the presence of new physics. By the Choi--Jamio\l kowski isomorphism~\cite{Choi:1975,Jamiolkowski:1972} this
matrix is a state of four qubits, two for the beams and two for the $\tau$ pair, to which the tools of entanglement theory apply.

In this paper we study the entanglement of this state at fixed scattering angle, where the Choi matrix describes a pure state. The question of how much
entanglement the process generates then splits in two: how much the output remembers the input, which we quantify with the negativity
$\mathcal N_{\rm in|out}$ between the beam and the $\tau$ spins, and how entangled the produced pair is, which we quantify with its
concurrence $\mathcal C$. We show that the two are related by an exact sum rule,
\begin{equation}
  (2\mathcal N_{\rm in|out})^2+\mathcal C^2+|\vec B|^2=1+\mathcal C_{e,\tau^+}^2 ,
  \label{eq:ruleintro}
\end{equation}
where $\vec B$ is the polarization of either $\tau$ lepton for unpolarized beams, and $\mathcal C_{e,\tau^+}$ is the concurrence between the beams and the $\tau^+$ alone, which vanishes in QED and is small in the SM. The rule expresses the monogamy of entanglement~\cite{Coffman:2000}: whenever the electron current conserves
chirality the beams act as a single qubit, which at fixed angle forms a pure state of three qubits with the two $\tau$ leptons, and
entanglement cannot be shared freely among them. It is also a complete complementarity relation~\cite{Englert:1996,Jakob:2003} for the
process rather than for one of its outputs: the more the dynamics entangles the $\tau$ pair, the less the output remembers the beam helicity.

The paper is organized as follows. Section~\ref{sec:setup} recalls the description of the process as a quantum state and introduces the
observables. Section~\ref{sec:pure} derives the sum rule at fixed angle, in QED and in the electroweak theory, and discusses its meaning.
Section~\ref{sec:fict} shows how the rule changes when the Choi matrix is averaged over the scattering angle and in the presence of new
physics, for which we introduce a witness of the breaking of the electron chirality. Section~\ref{sec:ccr} compares our results with
previous work, and Section~\ref{sec:conclusions} contains our conclusions.

\section{The process as a quantum state}
\label{sec:setup}

We consider $e^+e^-\to\tau^+\tau^-$ at tree level, taking the electrons massless and retaining the $\tau$ mass. The spins of the two beams are the
input of the process and the spins of the $\tau$ pair its output, both two-qubit systems. For events selected in a region $x$ of the $\tau$
phase space, the process is a linear, completely positive map $\Ix$ from the input state to the unnormalized output state, and it is fully
described by its Choi matrix~\cite{Choi:1975,Jamiolkowski:1972}
\begin{equation}
  \Choi=\frac14\sum_{I,J}\ketbra IJ\otimes\Ix\big(\ketbra IJ\big),
  \label{eq:choidef}
\end{equation}
where $I,J\in\{\up\up,\up\dn,\dn\up,\dn\dn\}$ label the two-beam states. We normalize the map to the unpolarized cross section of the
region $x$, the process normalization of Ref.~\cite{Altomonte:2026dee}, so that $\Tr\Choi=1$ and the Choi matrix is a state of four qubits, two for
the beams and two for the $\tau$ pair. The reconstruction of $\Choi$ from data taken with 16 settings of the beam polarizations is
discussed in Ref.~\cite{Altomonte:2026dee}, whose conventions we follow. All spin quantities are expressed in the center-of-mass frame, where
$\hat z$ is the direction of the $e^+$ beam, $\hat k$ that of the $\tau^+$, $\Theta$ the scattering angle between them and $\phi$ the
azimuth of the production plane around the beam axis. Both beam spins are quantized along the $e^-$ direction, so that
$\ket{\up\up}=e^-_Re^+_L$ and $\ket{\dn\dn}=e^-_Le^+_R$, and their transverse axes are tied to the production plane. Both $\tau$ spins are
quantized along $\hat k$ and described in the right-handed triad $\{\hat r,\hat n,\hat k\}$, with $\hat n=\hat z\times\hat k/\sin\Theta$
and $\hat r=\hat n\times\hat k$, so that the output states $\ket{\up\up}$ and $\ket{\dn\dn}$ have opposite $\tau$ helicities and
$\ket{\up\dn}$, $\ket{\dn\up}$ equal ones, and the tensor order of the output is $(\tau^-,\tau^+)$.

At a fixed solid angle $\Omega=(\Theta,\phi)$ the process has a single Kraus operator $K(\Omega)$, the amplitude matrix from the input to
the output spins. With massless electrons the photon and the $Z$ boson couple only to the inputs $\ket{\up\up}$ and $\ket{\dn\dn}$
(Section~\ref{sec:pure}), which we label with the electron helicity, $X=R$ for $\ket{\up\up}$ and $X=L$ for $\ket{\dn\dn}$. Up to an
overall factor, the corresponding columns of the amplitude matrix are, in the output basis $(\up\up,\up\dn,\dn\up,\dn\dn)$,
\begin{equation}
\begin{aligned}
  k_R&=\big((1-c_\Theta)\,a_R^+,\ \tilde m s_\Theta V_R,\ \tilde m s_\Theta V_R,\ (1+c_\Theta)\,a_R^-\big)^T,\\
  k_L&=\big((1+c_\Theta)\,a_L^+,\ -\tilde m s_\Theta V_L,\ -\tilde m s_\Theta V_L,\ (1-c_\Theta)\,a_L^-\big)^T,
\end{aligned}
\label{eq:EWamp}
\end{equation}
where $c_\Theta=\cos\Theta$, $s_\Theta=\sin\Theta$, $\beta=\sqrt{1-4m_\tau^2/s}$ is the velocity of the $\tau$ leptons and
$\tilde m=2m_\tau/\sqrt s$ their inverse Lorentz factor. The couplings are 
\begin{equation}
a_X^\pm=V_X\pm\beta A_X,
\label{eq:a_coup} 
\end{equation} 
with
\begin{equation}
  V_X(s)=Q_eQ_\tau+\frac{g^e_X\,g^\tau_V}{s_W^2c_W^2}\,\chi(s),\qquad
  A_X(s)=\frac{g^e_X\,g^\tau_A}{s_W^2c_W^2}\,\chi(s),
  \label{eq:VA}
\end{equation}
where $g^f_L=T^f_3-Q_fs_W^2$ and $g^f_R=-Q_fs_W^2$ are the couplings of the $Z$ boson to the fermion $f$, with $T^f_3=-\frac12$ and
$Q_f=-1$ for the charged leptons and $s_W$, $c_W$ the sine and cosine of the weak mixing angle,
$g^\tau_{V,A}=\frac12(g^\tau_L\pm g^\tau_R)$, and $\chi(s)=s/(s-m_Z^2+im_Z\Gamma_Z)$ is the ratio of the $Z$ boson and photon propagators.
Hence $V_X$ contains the photon and the vector part of the $Z$ boson, and $A_X$ the axial part, whereas in QED
$V_X=1$ and $A_X=0$. The entries with opposite $\tau$ helicities carry the chiral couplings of the $\tau$ lepton for $\beta\to1$, and the
helicity flips are suppressed by $\tilde m$. The full derivation of Eq.~\eqref{eq:EWamp} can be found in Ref.~\cite{Altomonte:2026dee}.

The Choi matrix at fixed angle is the projector onto the vectorized amplitude matrix $\ket{K(\Omega)}\!\rangle$, and that of a bin is the
average
\begin{equation}
  \widetilde{\mathcal I}_\Omega=\frac{\ket{K(\Omega)}\!\rangle\langle\!\bra{K(\Omega)}}{\langle\!\langle K(\Omega)|K(\Omega)\rangle\!\rangle},
  \qquad
  \Choi=\int_x d\Omega\;w_x(\Omega)\,\widetilde{\mathcal I}_\Omega,
  \qquad
  w_x(\Omega)=\frac{1}{\sigma_N}\frac{d\sigma_N}{d\Omega},
  \label{eq:mixture}
\end{equation}
where $\sigma_N$ is the unpolarized cross section of the bin. Since the output basis follows $\hat k$ and the transverse beam axes follow
the production plane, the average over a bin of finite width is a positive, unit-trace matrix that is not the state of any ensemble of
events, i.e.\ a \emph{fictitious state}~\cite{AfikdeNova:2022,Han:2026steer}. The physical maps are accessed with narrow bins,
$|\cos\Theta-\cos\Theta_0|<\delta$, for which $\Choi=\widetilde{\mathcal I}_{\Theta_0}+\mathcal O(\delta^2)$. In the following, unless a
bin is specified, the averaged matrix is that of the full phase space, i.e.\ of the whole range of the scattering angle,
$-1\le\cos\Theta\le1$.

We quantify the entanglement of the Choi matrix across a bipartition $A|B$ of its four spins with the negativity~\cite{Vidal:2002}
\begin{equation}
  \mathcal N_{A|B}(J)=\frac{\big\|J^{T_A}\big\|_1-\Tr J}{2}=\sum_{\lambda<0}|\lambda| ,
  \label{eq:negativity}
\end{equation}
the sum of the absolute values of the negative eigenvalues of the partial transpose on $A$. A separable matrix has a positive partial
transpose~\cite{Peres:1996}, so that $\mathcal N_{A|B}>0$ proves entanglement, and for unit trace and two four-dimensional parties the
negativity ranges from 0 to $\frac32$. We use two cuts: $\mathcal N_{\rm in|out}$, between the beam and the $\tau$ spins, and
$\mathcal N_{e^-\tau^-|e^+\tau^+}$, which vanishes if the process acts independently on the two particle lines. A vanishing
$\mathcal N_{\rm in|out}$ is necessary for the map to be entanglement breaking, i.e.\ a measurement of the beams followed by the
preparation of a $\tau$ state~\cite{Horodecki:2003}, and it is also sufficient when the input and the output supports of the Choi
matrix have dimension two and at most three, respectively~\cite{Horodecki:1996}, as in the SM. We refer to the entanglement of the Choi matrix across these cuts as
\emph{process entanglement}. For the $\tau$ pair produced by unpolarized beams we use the concurrence~\cite{Wootters:1998} and the
polarization vectors of the $\tau$ leptons,
\begin{equation}
  \rho_{\tau\tau}=\Tr_{\rm in}\Choi,\qquad
  \mathcal C=\max(0,\ell_1-\ell_2-\ell_3-\ell_4),\qquad
  B^-_i=\Tr\big[\rho_{\tau\tau}(\sigma_i\otimes\one)\big],
  \label{eq:obs}
\end{equation}
where $\ell_i$ are the square roots of the eigenvalues, in decreasing order, of
$\rho_{\tau\tau}(\sigma_y\otimes\sigma_y)\rho_{\tau\tau}^*(\sigma_y\otimes\sigma_y)$, the Pauli matrices are
$(\sigma_r,\sigma_n,\sigma_k)=(\sigma_x,\sigma_y,\sigma_z)$, and the polarization $\vec B^+$ of the $\tau^+$ is defined in the same way
with $\one\otimes\sigma_i$. Notice that the two polarization vectors coincide whenever charge-parity (CP) symmetry is conserved, as in the SM at tree level, since
the state of the pair is then symmetric under the exchange of the two $\tau$ spins, which are expressed in the same triad. Hence we write
$\vec B^-=\vec B^+\equiv\vec B$, and we distinguish the two vectors only in Section~\ref{sec:fict}, for the operators that violate CP.
Process entanglement goes beyond the entanglement of the final state: the negativity
$\mathcal N_{\rm in|out}$ has no counterpart as the entanglement of any output state, since it requires the coherence blocks between $\ket{\up\up}$ and
$\ket{\dn\dn}$, accessible directly only with transverse beam polarization, and measures how much of that coherence the process transmits as
entanglement.

\section{The sum rule at fixed angle}
\label{sec:pure}

\begin{figure}[tbp]
\centering
\includegraphics[width=\textwidth]{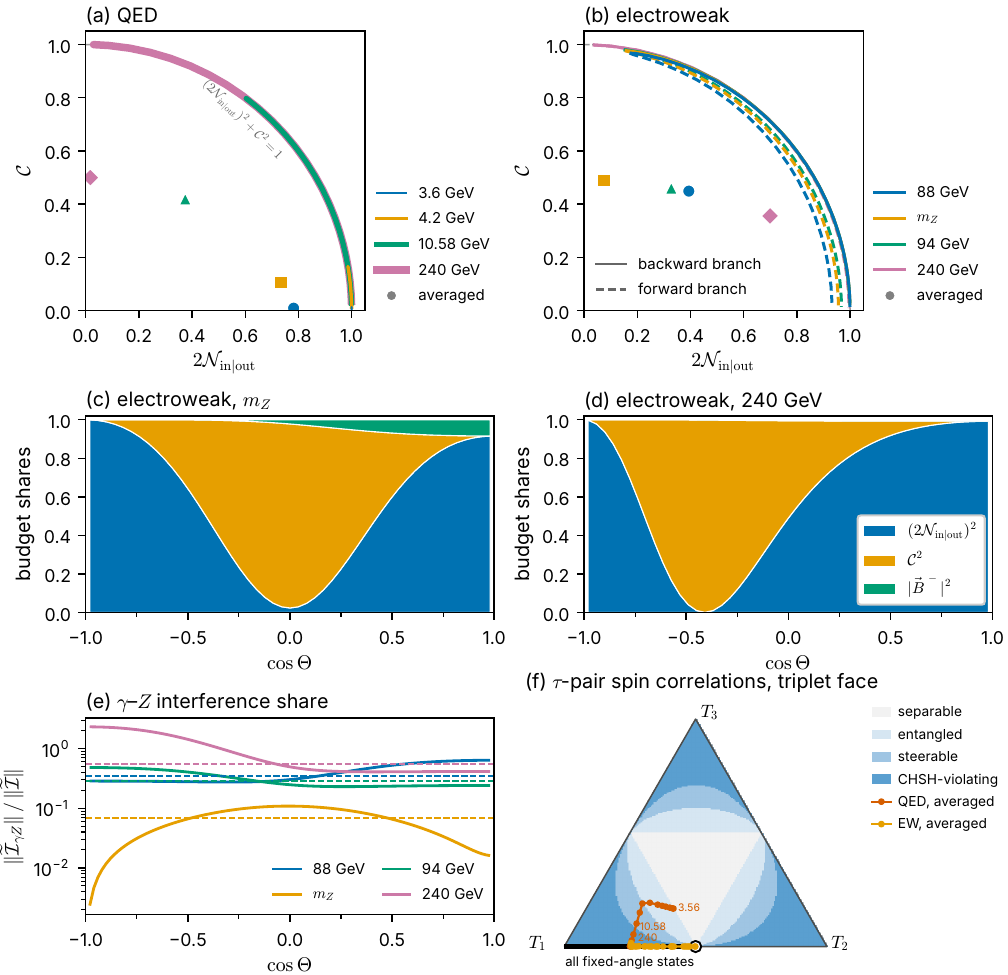}
\caption{Entanglement of the fixed-angle (pure) Choi matrices. (a) QED: all angles and energies lie on the circle
$(2\mathcal N_{\rm in|out})^2+\mathcal C^2=1$, on different arcs. (b) Electroweak process: the curves lie inside the unit circle, at radius $\sqrt{1-|\vec B|^2}$, since the $\tau$ polarization takes the remaining share. Each curve is traversed twice, backward angles (solid) up to the minimum of $\mathcal N_{\rm in|out}$ and forward angles (dashed) beyond it, which differ in $|\vec B|$.
The markers in (a, b) are the averaged matrices. (c, d) The three shares of
Eq.~\eqref{eq:rule} versus $\cos\Theta$ at the $Z$ pole and at 240~GeV. At 240~GeV $(2\mathcal N_{\rm in|out})^2$ nearly vanishes at its minimum,
where the map is close to entanglement breaking: the small residual comes from the $\tau$ mass. (e) $\gamma$--$Z$ interference share $\|\widetilde{\mathcal I}_{\gamma Z}\|/\|\widetilde{\mathcal I}\|$
at fixed angle (solid) and for the averaged matrix (dashed). (f) Spin correlations of the $\tau$ pair for unpolarized beams on the triplet face of the Bell tetrahedron,
with the regions of Ref.~\cite{Han:2026steer} (steerability from their sufficient criterion): all fixed-angle states lie on the thick half-edge,
while the averaged ones move into the interior in QED (labels: $\sqrt s$ in GeV) and stay on the edge with the $Z$ boson. All panels use the process normalization at each angle.}
\label{fig:purebudget}
\end{figure}

At fixed scattering angle the Choi matrix is pure: $\Tr\big(\widetilde{\mathcal I}_\Omega^{\,2}\big)=1$. The structure of its entanglement follows from a few properties of the amplitudes,
which yield the sum rule of Eq.~\eqref{eq:rule} and are summarized in Figure~\ref{fig:purebudget}. The dependence of each
entanglement measure on the scattering angle, and its comparison with the averaged matrices, are shown in
Ref.~\cite{Altomonte:2026dee}.

\subsection{The beam qubit}

For massless beams chirality coincides with helicity, and the photon, the $Z$ boson and any vector or axial-vector interaction couple to the electron
through $\bar e\gamma^\mu(v-a\gamma_5)e=(v+a)\,\bar e_L\gamma^\mu e_L+(v-a)\,\bar e_R\gamma^\mu e_R$, which never pairs $e_L$ with $e_R$. Because
of this \emph{beam chirality conservation}, only $\ket{\up\up}=e^-_Re^+_L$ and $\ket{\dn\dn}=e^-_Le^+_R$, with total spin projection $J_z=\pm1$
along the beam, produce a $\tau$ pair (Section~\ref{sec:setup}): the four-dimensional input acts as a single effective qubit. Only terms that
pair $e_L$ with $e_R$ break it: the electron mass, Higgs boson exchange (suppressed by the electron Yukawa coupling), electron dipole operators, and the
scalar contact term of Section~\ref{sec:fict}. The same statement at the $\tau$ vertex, \emph{$\tau$ chirality conservation}, confines the $\tau$
pair to the outputs $\{\ket{\up\up},\ket{\dn\dn}\}$ with opposite $\tau$ helicities, and is only approximate, since the $\tau$ mass allows
helicity flips.

At fixed scattering angle the Choi state of Eq.~\eqref{eq:mixture} is therefore
\begin{equation}
  \ket{\widetilde{\mathcal I}_\Theta}=\frac{\ket{\up\up}_{\rm in}\otimes\ket{k_R}+\ket{\dn\dn}_{\rm in}\otimes\ket{k_L}}{\sqrt{\|k_R\|^2+\|k_L\|^2}},
  \label{eq:choistate}
\end{equation}
with $k_R$ and $k_L$ the amplitude columns of Eq.~\eqref{eq:EWamp}, the $\tau$-pair states produced by the two beam helicities. Everything about
the entanglement of the process is contained in their norms and their overlap:
\begin{equation}
  A_{LR}=\frac{\|k_R\|^2-\|k_L\|^2}{\|k_R\|^2+\|k_L\|^2},\qquad
  A_{TT}=\frac{2|\langle k_R|k_L\rangle|}{\|k_R\|^2+\|k_L\|^2},\qquad
  \mathcal O=\frac{|\langle k_R|k_L\rangle|}{\|k_R\|\,\|k_L\|}=\frac{A_{TT}}{\sqrt{1-A_{LR}^2}} ,
  \label{eq:asym}
\end{equation}
where $A_{LR}$ is the left--right asymmetry of the rate at angle $\Theta$, and $A_{TT}$ the amplitude of its $\cos2\phi$ modulation for two fully
transversely polarized beams, with $\phi$ the azimuth of the production plane.

\subsection{Input--output entanglement is distinguishability}

Tracing the state~\eqref{eq:choistate} over the $\tau$ pair gives the state of the beam qubit,
\begin{equation}
  \rho_{\rm beam}=\frac{1}{\|k_R\|^2+\|k_L\|^2}
  \begin{pmatrix}\langle k_R|k_R\rangle & \langle k_L|k_R\rangle\\ \langle k_R|k_L\rangle & \langle k_L|k_L\rangle\end{pmatrix}
  =\frac12\begin{pmatrix}1+A_{LR} & A_{TT}\,e^{-i\alpha}\\ A_{TT}\,e^{i\alpha} & 1-A_{LR}\end{pmatrix},
  \label{eq:rhobeam}
\end{equation}
with $\alpha$ the phase of $\langle k_R|k_L\rangle$. Its eigenvalues $\lambda_\pm$ are the Schmidt weights of the pure state~\eqref{eq:choistate},
whose negativity is $\sqrt{\lambda_+\lambda_-}$, so $(2\mathcal N_{\rm in|out})^2=4\det\rho_{\rm beam}$, i.e.
\begin{equation}
  (2\mathcal N_{\rm in|out})^2=1-A_{LR}^2-A_{TT}^2=\big(1-A_{LR}^2\big)\big(1-\mathcal O^2\big).
  \label{eq:factor}
\end{equation}
The process entangles input with output to the extent that the output discriminates between the two inputs, either by \emph{how often} each input produces
a pair ($A_{LR}$) or by \emph{which} spin state it produces ($\mathcal O$). The $\tau$ pair from unpolarized beams, the other marginal of the same pure state,
has the same eigenvalues, so $4\lambda_+\lambda_-=2(1-\Tr\rho_{\tau\tau}^2)$ and
\begin{equation}
  \mathcal N_{\rm in|out}=\sqrt{\tfrac12\big(1-\Tr\rho_{\tau\tau}^2\big)} .
  \label{eq:purity}
\end{equation}
Input--output entanglement is the mixedness of the $\tau$ pair produced by unpolarized beams, and both forms need only beam chirality conservation.

\subsection{QED: parity turns distinguishability into concurrence}

In QED, retaining the $\tau$ mass, the columns of Eq.~\eqref{eq:EWamp} with $V_X=1$ and $A_X=0$ are, in the output basis
$(\up\up,\up\dn,\dn\up,\dn\dn)$,
\begin{equation}
  k_R=\big(1-c_\Theta,\ \tilde ms_\Theta,\ \tilde ms_\Theta,\ 1+c_\Theta\big)^T,\qquad
  k_L=\big(1+c_\Theta,\ -\tilde ms_\Theta,\ -\tilde ms_\Theta,\ 1-c_\Theta\big)^T .
  \label{eq:kqed}
\end{equation}
The norms are equal, $\|k_{R,L}\|^2=2(2-\beta^2s_\Theta^2)$, so $A_{LR}=0$, and $\langle k_R|k_L\rangle=2\beta^2s_\Theta^2$. Parity relates the two beam-helicity channels through a linear map of the $\tau$ spins,
\begin{equation}
  k_L=-(\sigma_y\otimes\sigma_y)\,k_R ,
  \label{eq:parity}
\end{equation}
where $\sigma_y\otimes\sigma_y$ sends $\ket{\up\up}\to-\ket{\dn\dn}$, $\ket{\dn\dn}\to-\ket{\up\up}$ and exchanges $\ket{\up\dn}$ and $\ket{\dn\up}$. The spin
flip that enters the concurrence, $\ket{\tilde\psi}=\sigma_y\otimes\sigma_y\ket{\psi^*}$, differs from this map by a complex conjugation,
and the two coincide because the tree-level amplitudes are real:
\begin{equation}
  \tilde k_R=-k_L .
  \label{eq:flip}
\end{equation}
Since the concurrence of a pure state $\psi$ is $|\langle\tilde\psi|\psi\rangle|/\langle\psi|\psi\rangle$, the overlap of the two outputs
is then the concurrence of each, and also of their mixture: $\mathcal C(k_R)=\mathcal C(k_L)=\mathcal C(\rho_{\tau\tau})=\mathcal O$. Notice that
parity alone gives $A_{LR}=0$ and equal concurrences for the two helicities, whereas their equality with the overlap also needs real
amplitudes: a relative phase between the helicity-conserving and the helicity-flip entries, as generated by absorptive parts beyond tree
level, makes $\mathcal C\neq \mathcal O$ and gives the $\tau$ leptons a polarization along $\hat n$. Equation~\eqref{eq:factor} with $A_{LR}=0$ then gives
\begin{equation}
  (2\mathcal N_{\rm in|out})^2+\mathcal C^2=1,\qquad
  \mathcal N_{\rm in|out}=\frac{\sqrt x}{1+x},\qquad
  \mathcal C=\frac{1-x}{1+x},\qquad x=1-\beta^2\sin^2\Theta,
  \label{eq:qedrule}
\end{equation}
i.e.\ $\mathcal N_{\rm in|out}=|\cos\Theta|/(1+\cos^2\Theta)$ and $\mathcal C=\sin^2\Theta/(1+\cos^2\Theta)$ for $\beta\to1$. With
$\tan(\vartheta/2)=\sqrt x$, $2\mathcal N_{\rm in|out}=\sin\vartheta$ and $\mathcal C=\cos\vartheta$: one \emph{entanglement angle}, $\vartheta$, fixes both,
and the less the $\tau$ pair reveals about the beam helicity, the more entangled it is. It also fixes the particle cut,
$\mathcal N_{e^-\tau^-|e^+\tau^+}=\frac12+\mathcal C$ (approximately with the $Z$ boson). The QED points lie on the circle of
Figure~\ref{fig:purebudget}a, each energy on a different arc. The angular dependence of the two cuts and of the concurrence is shown in Ref.~\cite{Altomonte:2026dee}.

\subsection{Coherence converted into entanglement, and entanglement created}

The overlap $\mathcal O$ distinguishes three regimes: a faithful copy of the beam qubit ($\mathcal O=0$), a Bell-state factory ($\mathcal O=1$), and the intermediate angles.
  \begin{itemize}[leftmargin=*]
    \item \emph{Faithful copy} ($\mathcal O=0$): at $\Theta=0,\pi$ for any energy and at threshold for any angle. At $\Theta=0$, $k_R\propto\ket{\dn\dn}$ and
      $k_L\propto\ket{\up\up}$: the angular momentum along the beam is carried by the $\tau$ spins, the outputs are orthogonal product states, the beam
      qubit is copied faithfully, and $2\mathcal N_{\rm in|out}=1$. What the $\tau$ pair inherits is coherence, not entanglement. The beams are
      independent and their spin state is a product, but the annihilation accepts only its $J_z=\pm1$ components and acts on both
      spins at once. For two beams polarized along $x$,
      $\ket{+x}\ket{+x}=\frac12(\ket{\up\up}+\ket{\up\dn}+\ket{\dn\up}+\ket{\dn\dn})$ contributes only through $\frac12(\ket{\up\up}+\ket{\dn\dn})$:
      two independent transverse polarizations become one coherent superposition of the two $J_z$ states, which the process copies onto the $\tau$
      pair, where its branches land on different $\tau^-$ and $\tau^+$ states. A local property of the initial state, the coherence between its two $J_z$ components, becomes a
      nonlocal one, the entanglement of two separate particles, $\mathcal C(\Theta\to0)=q_T\bar q_T$, with $q_T,\bar q_T$ the transverse polarization degrees of the two beams. With unpolarized or longitudinally
      polarized beams the pair is separable.
    \item \emph{Bell-state factory} ($\mathcal O=1$): at high energy and $\Theta=\pi/2$, where $k_R=k_L\propto\ket{\up\up}+\ket{\dn\dn}$. The process creates the
      $\tau$ entanglement with no input from the beams and keeps no memory of the input: $\mathcal N_{\rm in|out}=0$, and the channel is entanglement
      breaking. The amplitude matrix has rank one, $K\propto\ketbra{\Phi}{\chi}$, with $\ket\chi=(\ket{\up\up}+\ket{\dn\dn})/\sqrt2$ a state of the
      beams and $\ket\Phi$ the same state of the $\tau$ pair, so that an input state $\rin$ of the beams gives the output $\bra\chi\rin\ket\chi\,\ketbra\Phi\Phi$ up to a factor: the
      process measures the beams by projecting them onto $\ket\chi$ and prepares the same Bell state whatever the input, which only
      determines the rate.
    \item \emph{Intermediate angles} ($0<\mathcal O<1$). Both mechanisms contribute, which is why fully transversely polarized beams give $\mathcal C=1$ at every angle, and monogamy governs how the entanglement is shared: the fixed-angle Choi state is a pure state of three effective qubits, the beam qubit, $\tau^-$ and $\tau^+$. A $\tau$ pair in a
      pure maximally entangled state cannot be entangled with anything else, so $\mathcal N_{\rm in|out}$ must vanish. At the faithful-copy end the
      Choi state is a Greenberger--Horne--Zeilinger (GHZ) state, whereas at the Bell-factory end it is (beam qubit)$\,\otimes\,$(Bell pair).
  \end{itemize}

\subsection{Electroweak process: parity violation adds a third share}

With the $Z$ boson contribution two things change (Figure~\ref{fig:purebudget}b, c, d). First, $\|k_R\|\neq\|k_L\|$: $A_{LR}\neq0$, and the inputs are distinguishable by
rate as well as by state. Second, the spin-flip relation~\eqref{eq:flip} holds only approximately, and the single-helicity concurrences
differ. The rate asymmetry reappears instead as $\tau$ polarization: for $\beta\to1$ the $\tau$ pair produced by unpolarized beams has the
same Bloch vector as the beam qubit, a consequence of the equal couplings of the electron and of the $\tau$ lepton (Section~\ref{sec:fict}),
so that $|\vec B|=|A_{LR}|$ and $\mathcal C=A_{TT}=\mathcal O\sqrt{1-A_{LR}^2}$, with corrections of order $\tilde m^2$ from the $\tau$ mass. Notice that
the QED relation is therefore not approximately true with the $Z$ boson: part of the budget moves into a third share, the $\tau$ polarization, without which
$(2\mathcal N_{\rm in|out})^2+\mathcal C^2$ falls visibly below one. As a consequence of the forward--backward asymmetry, the angles at which
$\mathcal N_{\rm in|out}$ is smallest and the concurrence is largest move with the energy and no longer coincide (Figure~\ref{fig:purebudget}c, d): the minimum of
$\mathcal N_{\rm in|out}$ coincides with the maximum of $\mathcal C^2+|\vec B|^2$ and not with that of $\mathcal C$. The share of the
$\gamma$--$Z$ interference in the Choi matrix, $\|\widetilde{\mathcal I}_{\gamma Z}\|/\|\widetilde{\mathcal I}\|$, where
$\widetilde{\mathcal I}_{\gamma Z}$ collects the terms with one photon and one $Z$ boson amplitude and $\|\cdot\|$ is the Frobenius norm,
also depends strongly on the angle (Figure~\ref{fig:purebudget}e): it is largest in the backward direction at 240~GeV, where the photon and $Z$ boson
amplitudes partly cancel, varies by orders of magnitude at the $Z$ pole, and is much larger at suitable angles than for the averaged matrix, where the parts
odd in $\cos\Theta$ cancel.

\subsection{The entanglement budget sum rule}

These observations are organized by one relation: if the beam current conserves chirality, the fixed-angle Choi state obeys exactly
\begin{equation}
  \mathcal B\equiv(2\mathcal N_{\rm in|out})^2+\mathcal C^2+|\vec B|^2=1+\mathcal C_{e,\tau^+}^2 ,
  \label{eq:rule}
\end{equation}
where $\vec B$ is the polarization of the $\tau$ leptons of Eq.~\eqref{eq:obs} and $\mathcal C_{e,\tau^+}$ the concurrence between
the beam qubit and the $\tau^+$, equal to $\mathcal C_{e,\tau^-}$ when the state is symmetric under the exchange of the two $\tau$ leptons, as in the SM at tree level. The three shares are the input--output link, the
$\tau$-pair entanglement and the $\tau$ polarization (Figure~\ref{fig:purebudget}). The budget $\mathcal B$ is a sum of squares, in which
$2\mathcal N_{\rm in|out}$, not $\mathcal N_{\rm in|out}$, enters.

Notice that Eq.~\eqref{eq:rule} uses only beam chirality conservation, which makes the input a qubit, and it therefore holds for any
$\tau$ mass. The budget $\mathcal B=1$ needs in addition $\mathcal C_{e,\tau^\pm}=0$, which $\tau$ chirality conservation ensures in the
limit $\beta\to1$. Neither step uses parity, lepton universality, CP, the gauge group, the number of exchanged bosons or the reality of
the amplitudes, and the result holds for the full SM, any $Z'$ and any vector contact interaction. With a massive $\tau$ lepton the budget
stays at one in general only for a vector-like $\tau$ coupling, as in QED: in the SM the departure requires the $\tau$ mass, and it arises from its
combination with parity violation, which the phase that the $Z$ boson width gives to the amplitudes modifies. The departure is
small, since $\mathcal C_{e,\tau^\pm}^2$ is at most of order $10^{-5}$ near the $Z$ pole and at 240~GeV, and reaches a few percent only near the
chiral zeros of Section~\ref{sec:fict}, the energies at which a pair of couplings $a_X^\pm$ nearly vanishes and the leading amplitude is suppressed. If CP is violated the two polarizations differ: the rule then holds
with $\vec B^-$ and $\mathcal C_{e,\tau^+}$, which we take as the definition of $\mathcal B$, and equally with $\vec B^+$ and
$\mathcal C_{e,\tau^-}$. If
beam chirality is broken, instead, Eq.~\eqref{eq:rule} does not apply (Section~\ref{sec:fict}).

\subsubsection{As a complementarity relation}

Equation~\eqref{eq:rule} is a complete complementarity relation~\cite{Englert:1996,Jakob:2003}. For a qubit in a pure global state, the
predictability $\mathcal P$ (the population imbalance), the visibility $\mathcal V$ (the coherence) and the concurrence $\mathcal C_{\rm rest}$ with the rest
of the system obey $\mathcal P^2+\mathcal V^2+\mathcal C_{\rm rest}^2=1$: entanglement with something else uses up what the qubit loses in predictability and
visibility. When the $\tau$ current also conserves chirality and $\beta\to1$, the state of the $\tau$ pair is confined to the subspace spanned by
$\ket{\up\up}$ and $\ket{\dn\dn}$: the pair is produced in a superposition of the two, or in a mixture of such superpositions when the
beams are unpolarized. The pair then behaves as a single qubit that has $\ket{\up\up}$ and $\ket{\dn\dn}$ as basis states and whose value is
written in both $\tau$ leptons at once, as in a repetition code.
The predictability of this qubit is the difference between the probabilities of finding the pair in $\ket{\up\up}$ and in $\ket{\dn\dn}$,
which either $\tau$ lepton displays as its polarization along $\hat k$, hence $\mathcal P=|\vec B|$. Its visibility is twice the modulus of the coherence between $\ket{\up\up}$ and $\ket{\dn\dn}$, which the concurrence $\mathcal C$ of the pair quantifies. Lastly, the beam qubit and the $\tau$ qubit are in a pure state
of two qubits, for which the concurrence is twice the negativity, and the entanglement of the $\tau$ qubit with the beam qubit is therefore
$2\mathcal N_{\rm in|out}$. A single $\tau$ lepton, instead, carries the value of the qubit but not its coherence, and it is therefore not entangled with the beam qubit. 

In the same chiral limit, the process at fixed angle is a $2\times2$ matrix
$M=(k_R\;k_L)$ mapping the beam qubit onto the $\tau$ qubit with basis $\{\ket{\up\up},\ket{\dn\dn}\}$. From Eq.~\eqref{eq:EWamp},
$k_R=((1-c_\Theta)a_R^+,(1+c_\Theta)a_R^-)$ and $k_L=((1+c_\Theta)a_L^+,(1-c_\Theta)a_L^-)$, and with $D=\Tr M^\dagger M$
\begin{equation}
\begin{gathered}
  2\mathcal N_{\rm in|out}=\frac{2|\det M|}{D},\qquad
  \mathcal C=\frac{2(1-c_\Theta^2)\,\big|a_R^+a_R^{-*}+a_L^+a_L^{-*}\big|}{D},\\
  |\vec B|=\frac{\big|\,|k_{R,1}|^2+|k_{L,1}|^2-|k_{R,2}|^2-|k_{L,2}|^2\big|}{D}.
\end{gathered}
  \label{eq:closed}
\end{equation}
Here $\mathcal C$ is twice the coherence of the $\tau$ qubit, since $a\ket{\up\up}+b\ket{\dn\dn}$ has concurrence $2|ab|$, and $|\vec B|$ is its
longitudinal Bloch component. The rule is then the identity $(\lambda_++\lambda_-)^2=(\lambda_+-\lambda_-)^2+4\lambda_+\lambda_-$ for the Schmidt weights $\lambda_\pm$,
the eigenvalues of $\rho_{\rm beam}$ in Eq.~\eqref{eq:rhobeam}, which sum to one and are also the eigenvalues of
$\rho_{\tau\tau}=MM^\dagger/D$: the first term on the right is the squared Bloch length of the $\tau$ qubit, $|\vec B|^2+\mathcal C^2$,
and the second is $(2\mathcal N_{\rm in|out})^2$. The beam qubit has the same Bloch length, and the same identity gives
Eq.~\eqref{eq:factor} in terms of beam asymmetries alone.

With $m_\tau\neq0$ the $\tau$ pair leaves the subspace spanned by $\ket{\up\up}$ and $\ket{\dn\dn}$ but is still confined to a
two-dimensional subspace, the one spanned by $k_R$ and $k_L$. The same identity for the Schmidt weights $\lambda_\pm$, which holds for
any $\tau$ mass, still gives $\mathcal P^2+\mathcal V^2+(2\mathcal N_{\rm in|out})^2=1$ for the corresponding qubit. A basis of two
orthogonal product states of the $\tau$ leptons exists, however, only if $\mathcal C_{e,\tau^\pm}=0$. This is the case of QED, where the
columns of Eq.~\eqref{eq:kqed} are
\begin{equation}
  k_{R,L}=(1\mp\sqrt x)\,\ket{\up\up}_{\hat a}+(1\pm\sqrt x)\,\ket{\dn\dn}_{\hat a},
  \label{eq:qbasis}
\end{equation}
where $x$ is given in Eq.~\eqref{eq:qedrule} and 
\begin{equation}
  \hat a=\frac{c_\Theta\,\hat k-\tilde m s_\Theta\,\hat r}{\sqrt x}
\end{equation}
is a unit vector in the scattering plane, and $\ket{\up\up}_{\hat a}$ and $\ket{\dn\dn}_{\hat a}$ are the states with both
spins quantized along this direction. The $\tau$ mass thus rotates the common spin axis from the axis
of flight $\hat k$ at high energy to the beam axis $\hat z=c_\Theta\hat k-s_\Theta\hat r$ at threshold, and the identifications
$\mathcal P=|\vec B|$ and $\mathcal V=\mathcal C$ hold in the rotated basis. The axis $\hat a$ defines the off-diagonal basis of Ref.~\cite{Parke:1996pr},
introduced for top-quark pairs, in the case of a vector coupling. With the $Z$ boson the axis depends on the chiral couplings and hence on
the beam helicity. In the SM the two columns therefore select different
axes and no such basis exists, so that $\mathcal P$ and $\mathcal V$ lose their separate identification with $|\vec B|$ and
$\mathcal C$: only the sum $\mathcal P^2+\mathcal V^2=\mathcal C^2+|\vec B|^2-\mathcal C_{e,\tau^+}^2$ is fixed, as
Eq.~\eqref{eq:rule} states.

\subsubsection{As monogamy of entanglement}

The rule itself follows from the monogamy of entanglement, since the beam side is still a qubit and the Choi state is a pure state of
three qubits $(e,\tau^-,\tau^+)$. Entanglement cannot be shared freely: for three qubits $A$, $B$ and $C$, the entanglement of $A$ with
the other two bounds the sum of its entanglements with each of them~\cite{Coffman:2000}. For pure states the difference is the
three-tangle $\tau_3$,
\begin{equation}
  4\det\rho_A=\mathcal C_{AB}^2+\mathcal C_{AC}^2+\tau_3 ,
  \label{eq:ckw}
\end{equation}
where $4\det\rho_A$ quantifies the entanglement of $A$ with the pair $BC$, and $\tau_3$ does not depend on the qubit chosen. The
three-tangle measures the entanglement shared by all three qubits, and it separates the two classes of tripartite entanglement, the GHZ
class ($\tau_3\neq0$) and the $W$ class ($\tau_3=0$)~\cite{Dur:2000}.

For the beam qubit
$4\det\rho_e=(2\mathcal N_{\rm in|out})^2$, for the $\tau^-$ $4\det\rho_{\tau^-}=1-|\vec B|^2$, and subtracting the two relations gives
Eq.~\eqref{eq:rule} with no further assumption: the beam side contributes $\mathcal C_{e,\tau^+}$, the $\tau^-$ side the concurrence
$\mathcal C$ of the pair. The relation for the beam qubit also gives the three-tangle of the process,
$\tau_3=(2\mathcal N_{\rm in|out})^2-\mathcal C_{e,\tau^-}^2-\mathcal C_{e,\tau^+}^2$: in the SM almost all the entanglement between the
beams and the $\tau$ pair is shared by the three qubits, and almost none of it is found in the beam qubit and a single $\tau$ lepton.
Equivalently, $\tau_3$ is four times the modulus of Cayley's hyperdeterminant of the normalized $2\times2\times2$ array of helicity
amplitudes~\cite{Coffman:2000,Miyake:2003tee},
\begin{equation}
\begin{gathered}
  \tau_3=\frac{4|\mathcal H|}{(\|k_R\|^2+\|k_L\|^2)^2},\\
  \mathcal H=\big(k_R^{\up\up}k_L^{\dn\dn}+k_L^{\up\up}k_R^{\dn\dn}-2k_R^{\up\dn}k_L^{\up\dn}\big)^2
  -4\big[k_R^{\up\up}k_R^{\dn\dn}-(k_R^{\up\dn})^2\big]\big[k_L^{\up\up}k_L^{\dn\dn}-(k_L^{\up\dn})^2\big],
\end{gathered}
  \label{eq:tangle}
\end{equation}
where $k_X^{AB}$ is the entry of the column $k_X$ of Eq.~\eqref{eq:EWamp} for the $\tau$ spins $AB$, and $\mathcal H$ is the discriminant of the quadratic form
$\det(x\,k_R+y\,k_L)$, with $k_R$ and $k_L$ read as $2\times2$ matrices in the spins of the two $\tau$ leptons. For $\beta\to1$ it reduces
to $\tau_3=4|\det M|^2/D^2=(2\mathcal N_{\rm in|out})^2$, and in QED $\mathcal H=16x$ and $\tau_3=4x/(1+x)^2$ for any $\tau$ mass.
In QED $\mathcal C_{e,\tau^\pm}=0$ exactly, because $k_R$ and $k_L$ span the subspace of the two orthogonal product states of Eq.~\eqref{eq:qbasis}, so that $(2\mathcal N_{\rm in|out})^2=\tau_3$: all the input--output entanglement is genuinely tripartite and the Choi state lies in the
GHZ class wherever $x>0$, that is, except at the Bell-factory point, where $\tau_3=0$.

The three-tangle also has an operational meaning for the process. Consider the ensembles of pure states of the beam qubit that average
to the unpolarized one, each of which is obtained from fully polarized beams, since only the components $\ket{\up\up}$ and
$\ket{\dn\dn}$ of their product state contribute. The largest average concurrence of the $\tau$ pair over such ensembles, with each beam
state weighted by its rate, is the concurrence of assistance~\cite{DiVincenzo:1998zz,Laustsen:2002ypr},
$\mathcal C_a=\ell_1+\ell_2+\ell_3+\ell_4$ in the notation of Eq.~\eqref{eq:obs}. For a pure state of three qubits
$\mathcal C_a^2=\mathcal C^2+\tau_3$~\cite{Gour:2005rbz}, and with Eq.~\eqref{eq:rule}
\begin{equation}
  \mathcal C_a^2=\mathcal C^2+\tau_3=1-|\vec B|^2-\mathcal C_{e,\tau^-}^2 .
  \label{eq:assist}
\end{equation}
In other words, the entanglement shared by the three qubits is the entanglement of the $\tau$ pair that the polarization of the beams
can unlock. In QED $\mathcal C_a=1$ at every angle and energy, and the two beam states that reach it are those of fully transversely
polarized beams. With the $Z$ boson at 240~GeV and $\cos\Theta=0.3$, the concurrence rises from 0.43 for unpolarized beams to 0.997 for
the best pair of beam states.

\subsubsection{The CHSH operator and the geometry of the $\tau$-pair states}

Finally, the budget constrains the largest value of the Clauser--Horne--Shimony--Holt (CHSH) operator: the $\tau$ pair, whose spin-correlation matrix has signed singular values
$(1,\mathcal C,-\mathcal C)$, exactly in QED and up to small $\tau$-mass corrections with the $Z$ boson, reaches $2\sqrt{1+\mathcal C^2}$, and the
fixed-angle Choi state, which is effectively a pure state of two qubits, gives $2\sqrt{1+(2\mathcal N_{\rm in|out})^2}$. Notice that only the
first value is the parameter of a Bell test, since the two $\tau$ leptons can be spacelike separated whereas the input and the output of the
process cannot: the second value is a property of the Choi state, which quantifies the correlations between the preparation of the beams and
the spins of the $\tau$ pair. With this proviso, the rule prevents the two values from being large at the same time. Geometrically, every fixed-angle $\tau$ pair, in QED and with the $Z$ boson, sits on one half-edge of the face of
the Bell tetrahedron spanned by the three triplet states (Figure~\ref{fig:purebudget}f), from the separable midpoint (faithful copy) to the vertex
(Bell factory). This is the edge traced by $q\bar q\to t\bar t$ at $\Theta=\pi/2$ in Ref.~\cite{Han:2026steer}, here at every angle in a
$\Theta$-dependent spin basis. The singlet never contributes, as expected for production through a vector current.

\section{Angular average and new physics}
\label{sec:fict}

The sum rule~\eqref{eq:rule} holds for the pure Choi matrices at fixed angle, in the SM and in any theory that conserves chirality at the
beam vertex. It changes as follows when the Choi matrix is averaged over a bin in the scattering angle, which turns it into a fictitious state
(Section~\ref{sec:setup}), and when physics beyond the Standard Model (BSM), described by operators of the SM effective field theory
(SMEFT), is included.

We start with the binning, which can only decrease the budget, and we denote by $\bar{\mathcal B}\equiv\mathcal B(\Choi)$ the budget of Eq.~\eqref{eq:rule} evaluated
on the averaged Choi matrix of the bin, with $\mathcal N_{\rm in|out}$, $\mathcal C$ and $\vec B$ computed from $\Choi$ and its $\tau$-pair
state, rather than the mean of the fixed-angle budgets. Each share of $\mathcal B$ is a non-negative convex function of the Choi matrix, and so
is its square. Jensen's inequality applied to Eq.~\eqref{eq:mixture} and the sum rule at each angle then give, if beam chirality is conserved,
\begin{equation}
  \bar{\mathcal B}\le\int_x d\Omega\;w_x\,\mathcal B(\widetilde{\mathcal I}_\Omega)=1+\int_x d\Omega\;w_x\,\mathcal C_{e,\tau^+}^2 ,
  \label{eq:Bbound}
\end{equation}
where $w_x$ is the weight of Eq.~\eqref{eq:mixture}. The budget of the averaged matrix therefore cannot exceed the mean of the fixed-angle
budgets, which is one up to the small excess $\mathcal C_{e,\tau^+}^2$, and $1-\bar{\mathcal B}$ is the budget lost to the average. 

\begin{figure}[tbph!]
\centering
\includegraphics[width=\textwidth]{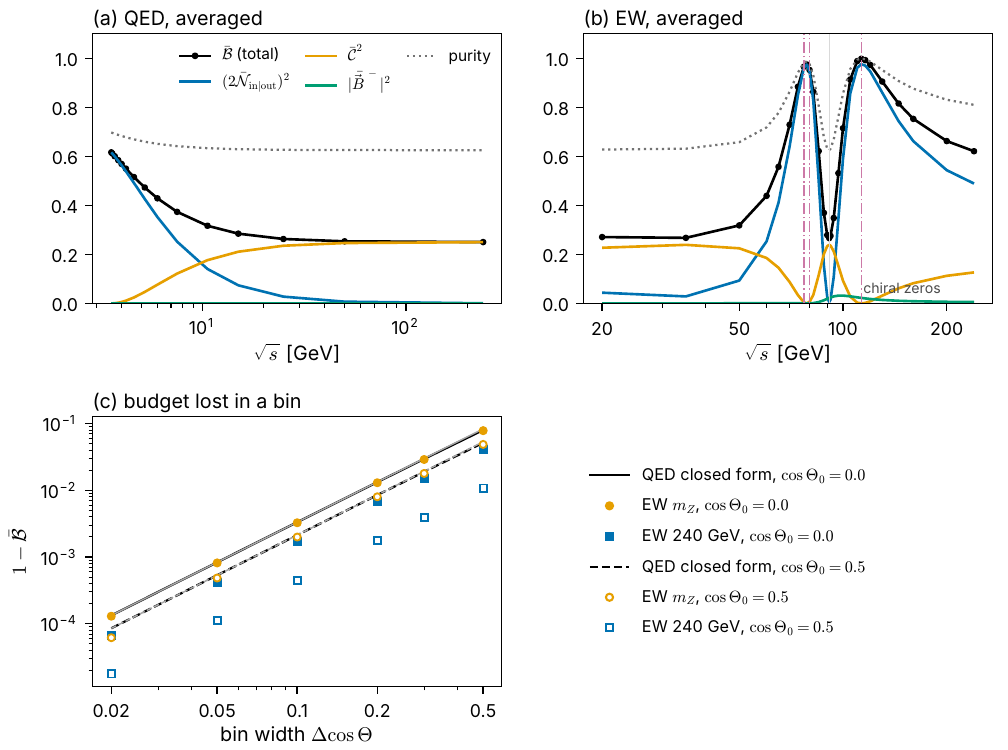}
\caption{Entanglement budget of the averaged (fictitious) Choi matrices. (a, b) Shares of $\bar{\mathcal B}$ and purity of the averaged matrix
versus $\sqrt s$ in QED and in the electroweak process. The dash-dotted lines in (b) mark the chiral zeros, the energies at which the real parts of the
couplings $a^\pm_X$ vanish: those of $a_L^+$ and $a_R^-$ at two nearby energies below the pole, and those of $a_R^+$ and $a_L^-$ together above it. (c) Budget lost in a bin of finite width: QED closed form~\eqref{eq:qedavg} (black), its narrow-bin limit (grey),
and the full electroweak computation (markers), for bins centered at $\cos\Theta_0=0$ (filled) and 0.5 (open).}
\label{fig:fictbudget}
\end{figure}

In QED the inequality is an equality only if $K(\Omega)$ is proportional to a fixed matrix over the bin, so that every angle gives the
same Choi matrix. For massless $\tau$ leptons the angular dependence is explicit: with $c\equiv\cos\Theta$, the matrix $M=(k_R\;k_L)$
of Section~\ref{sec:pure} is $M(\Theta)=(1+c)\,u+(1-c)\,v$, where the matrices $u$ and $v$ collect the couplings $a_L^+$, $a_R^-$ and
$a_R^+$, $a_L^-$ of Eq.~\eqref{eq:a_coup}, respectively, and do not depend on the angle. Since the Choi matrix is quadratic in $M$, its average over a bin
$c_1\le c\le c_2$ needs only the three integrals $I_\pm=\int_{c_1}^{c_2}(1\pm c)^2\,dc$ and $I_0=\int_{c_1}^{c_2}(1-c^2)\,dc$. In QED
they give
\begin{equation}
  2\bar{\mathcal N}_{\rm in|out}=\frac{|I_+-I_-|}{I_++I_-},\qquad
  \bar{\mathcal C}=\frac{2I_0}{I_++I_-},\qquad
  1-\bar{\mathcal B}=\frac{4\,(I_+I_--I_0^2)}{(I_++I_-)^2}\simeq\frac{\Delta^2}{3(1+\cos^2\Theta_0)^2},
  \label{eq:qedavg}
\end{equation}
where the last form holds for a narrow bin of width $\Delta=c_2-c_1$ centered at $\cos\Theta_0$. The loss is proportional to the Gram
determinant of the two angular functions $1\pm c$, which is non-negative by the Cauchy--Schwarz inequality and vanishes only for a bin of
zero width. For the averaged matrix of the full phase space $I_+=I_-=2I_0$, and hence $\bar{\mathcal C}=\frac12$ and
$\bar{\mathcal N}_{\rm in|out}=0$ at high energy. Figure~\ref{fig:fictbudget} shows the budget of the averaged matrices, which stay
nearly pure at the chiral zeros,\footnote{The average preserves purity when one of the two angular structures disappears, i.e.\
when both couplings of $u$ or both couplings of $v$ vanish, since $M(\Theta)$ is then proportional to a fixed matrix. By lepton
universality $a_R^+=a_L^-$, and their real parts vanish together at one energy above the $Z$ pole, the upper chiral zero. Below the pole
the real parts of $a_L^+$ and $a_R^-$ vanish instead at two nearby energies, and the purity is largest between them. The zeros are only
approximate because the $Z$ boson width gives the couplings an imaginary part.} and the loss in bins of finite width.

Coming back to BSM physics, we describe the new interactions with the dimension-six operators of the
SMEFT~\cite{Buchmuller:1986,Grzadkowski:2010,Brivio:2017}, which are suppressed by the square of the new-physics scale $\Lambda$, with the conventions of Ref.~\cite{Altomonte:2026dee}. The coefficients are defined in the broken phase and in units of TeV$^{-2}$, i.e.\ with
$\Lambda=1$~TeV. The coefficients $C_{HL}=C_{Hl}^{(1)}+C_{Hl}^{(3)}$ and $C_{He}$ of the Higgs-current operators shift the couplings of
the $Z$ boson to the left- and right-handed $\tau$ lepton, and $C_{XY}$ multiply the vector contact terms
$(\bar e\gamma_\mu P_Xe)(\bar\tau\gamma^\mu P_Y\tau)/\Lambda^2$, with $X,Y=L,R$ the chiralities of the electron and of the $\tau$ lepton.
The coefficients $C_{\tau\gamma}$ and $C_{\tau Z}$ multiply the dipole term $v\,\bar\tau_R\sigma^{\mu\nu}\tau_LF_{\mu\nu}/\sqrt2\Lambda^2$
and its analogue with $Z_{\mu\nu}$, together with their Hermitian conjugates, where $v$ is the vacuum expectation value of the Higgs
boson: their real parts give the magnetic dipoles of the $\tau$ lepton and their imaginary parts the electric, CP-odd ones. Finally, $C_S$
multiplies the chiral scalar term $(\bar eP_Re)(\bar\tau P_L\tau)/\Lambda^2$, whose Hermitian conjugate carries $C_S^*$. In the Warsaw
basis~\cite{Grzadkowski:2010} $C_{LR}=C_{le}^{ee\tau\tau}$, $C_{RL}=C_{le}^{\tau\tau ee}$ and $C_S=-2C_{le}^{e\tau\tau e}$, where the last
relation follows from the Fierz identity
$(\bar\psi_1\gamma^\mu P_L\psi_2)(\bar\psi_3\gamma_\mu P_R\psi_4)=-2(\bar\psi_1P_R\psi_4)(\bar\psi_3P_L\psi_2)$.

The new interactions can modify the budget in two ways, according to the vertex at which they break chirality. If they break
beam chirality, more than two input states contribute and Eq.~\eqref{eq:rule} does not apply: the beams are no longer a single qubit, and
the Choi state is a state of four qubits, for which monogamy holds only as an inequality~\cite{Osborne:2006pmn}. The fixed-angle Choi state is still
pure, and with Schmidt weights $\lambda_i$ across in$|$out the combination
\begin{equation}
  W\equiv(2\mathcal N_{\rm in|out})^2-2\big(1-\Tr\rho_{\tau\tau}^2\big)=8\sum_{p<p'}x_px_{p'}\;\ge0,\qquad x_p=\sqrt{\lambda_i\lambda_j},\ p=\{i,j\},
  \label{eq:W}
\end{equation}
vanishes if and only if at most two Schmidt weights are nonzero, i.e.\ whenever the Choi state has Schmidt rank at most two, which beam chirality conservation guarantees whatever happens on the $\tau$ side. This holds at fixed angle, where the Choi state is pure. In a bin, if beam chirality is conserved, $W\le0$ for any $\tau$ mass, since $(2\mathcal N_{\rm in|out})^2$ and $\Tr\rho_{\tau\tau}^2$ are convex functions of the Choi matrix and $W$ vanishes at each angle. For $\beta\to1$ the $\tau$ pair stays in
$\{\ket{\up\up},\ket{\dn\dn}\}$ and its purity is set by its Bloch vector,
$2(1-\Tr\rho_{\tau\tau}^2)=1-\mathcal C^2-|\vec B|^2$, so that $W=\bar{\mathcal B}-1$, where $\bar{\mathcal B}$ is the budget of the
averaged matrix defined in Eq.~\eqref{eq:Bbound}, and $1-\bar{\mathcal B}$, the budget lost to the average, equals
$\Delta^2/[3(1+\cos^2\Theta_0)^2]$ in QED for a narrow bin. Beam-chirality breaking is therefore signaled by an excess of $W$ over its SM value
in the same bin. A chirality-flipping amplitude of strength $C$ adds a third weight $\lambda_3\propto|C|^2$, so that $W\propto|C|$ for the scalar operator, whereas for the electron dipoles $W\propto m_\tau$. The witness $W$ thus signals the opening of additional input states, i.e.\ beam-chirality breaking, although $W=0$ does not exclude it, and when beam chirality is conserved $\mathcal B-1=\mathcal C_{e,\tau^+}^2$ measures $\tau$-side breaking alone. Notice that the blocks of the Choi matrix that connect inputs of opposite beam chirality are themselves
linear in the coefficient, and $W$ collects them in a single quantity that depends neither on the phase of the coefficient nor on the choice
of the spin bases. As a caveat, $W$ is not analytic at $C=0$, so that the statistical fluctuations of these blocks bias its estimator upward
and the bound on $|C|$ is set by their precision.

\begin{table}[h]
\centering\small
\renewcommand{\arraystretch}{1.2}
\begin{tabular}{@{}>{\raggedright}p{2.6cm}>{\raggedright}p{5.2cm}>{\raggedright}p{4.7cm}p{2.6cm}@{}}
\toprule
symmetry & imprint on the Choi matrix & broken at dimension six by & response\\
\midrule
electron chirality & beam qubit, Schmidt rank 2, $W=0$ & $O_{le}^{e\tau\tau e}$ (scalar after Fierz), electron dipoles & $W\propto|C|$\tabularnewline
$\tau$ chirality & $\mathcal C_{e,\tau^\pm}=0$, $\mathcal B=1$ & $\tau$ dipoles (and $m_\tau$ with parity violation, modified by the phase of the $Z$ width) & $\mathcal B-1\ge0$, with $\Delta\mathcal B$ containing a term linear in $C$, of either sign\tabularnewline
$e\leftrightarrow\tau$ exchange & in--out symmetric Choi: $\mathcal C=A_{TT}$, $|\vec B|=|A_{LR}|$ & $\tau$-only $Z$ boson couplings, $C_{le}^{ee\tau\tau}\neq C_{le}^{\tau\tau ee}$ & linear\tabularnewline
parity & $A_{LR}=0$, $k_L=-(\sigma_y\otimes\sigma_y)k_R$, and with real amplitudes $|\vec B|=0$, $\mathcal C=\mathcal O$ & the $Z$ boson couplings & budget moves to $|\vec B|^2$\tabularnewline
CP & $\vec B^-=\vec B^+$ & $\mathrm{Im}\,C_{\tau\gamma}$, $\mathrm{Im}\,C_{\tau Z}$, and $\mathrm{Im}\,C_S$ (transverse beams) & linear\tabularnewline
\bottomrule
\end{tabular}
\caption{Symmetries of $e^+e^-\to\tau^+\tau^-$, their imprint on the fixed-angle Choi matrix, and the dimension-six operators that break them. The last column gives the dependence of the corresponding quantity on the coefficient of the operator.}
\label{tab:sym}
\end{table}

\begin{figure}[tbp]
\centering
\includegraphics[width=\textwidth]{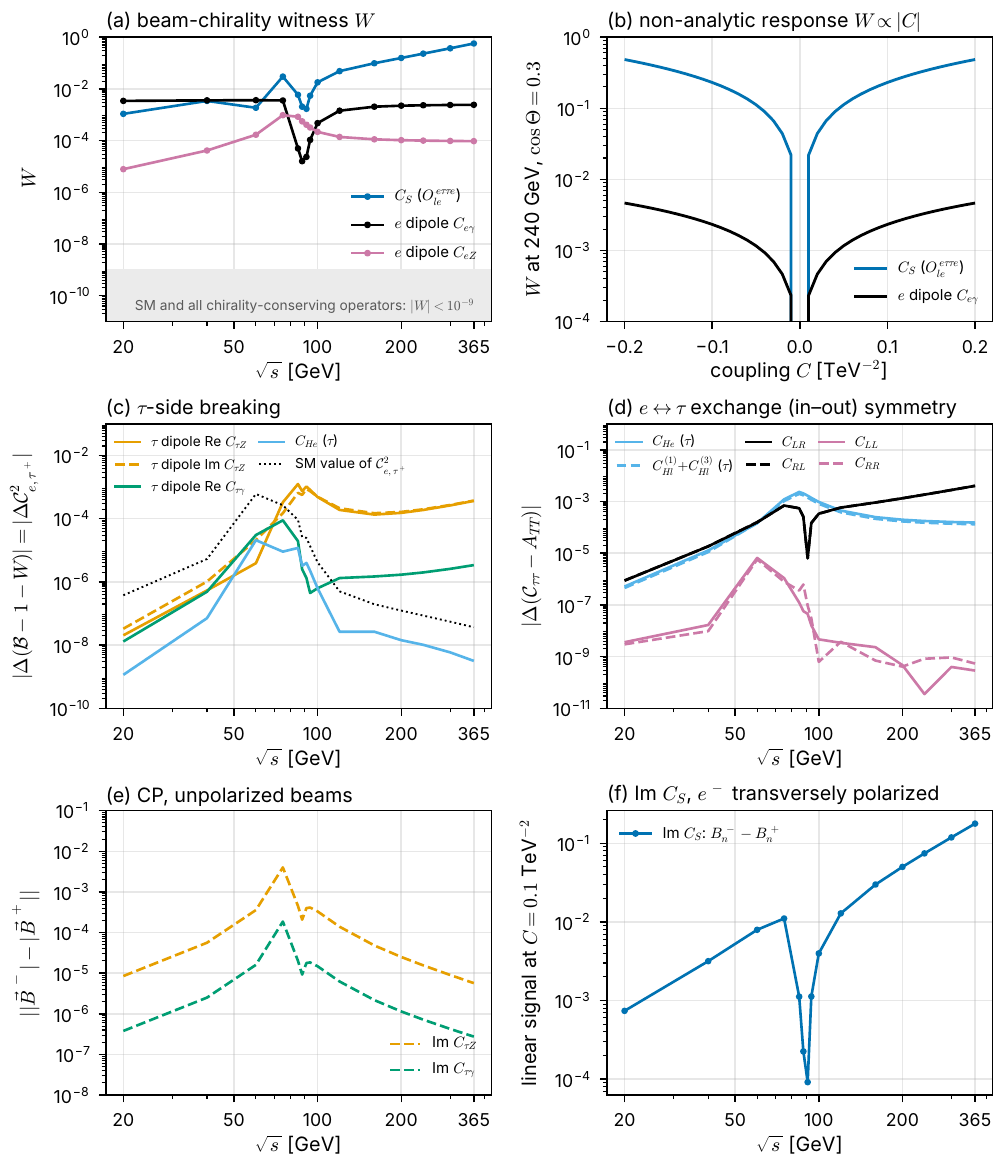}
\caption{The budget and the witness for dimension-six operators at $\cos\Theta=0.3$, with $C=0.1~\mathrm{TeV}^{-2}$. (a) Witness $W$ of
Eq.~\eqref{eq:W}: only the operators that flip the electron chirality give a nonzero value (the electron dipoles $C_{e\gamma}$, $C_{eZ}$ are
included for illustration, with the normalization of the $\tau$ dipoles). (b) Its non-analytic dependence on the coupling at 240~GeV. (c) $\tau$-side
breaking, $|\Delta\mathcal C_{e,\tau^+}^2|=|\Delta(\mathcal B-1-W)|$, with the SM value of $\mathcal C_{e,\tau^+}^2$ for comparison. (d) Breaking of the
$e\leftrightarrow\tau$ (in--out) symmetry. (e) CP with unpolarized beams. (f) Linear CP-odd signal of $\mathrm{Im}\,C_S$ with a transversely polarized
electron beam.}
\label{fig:bsmbudget}
\end{figure}

More generally, each ingredient of the derivation of the sum rule is a symmetry of the process with its own imprint on the Choi matrix (Table~\ref{tab:sym},
Figure~\ref{fig:bsmbudget}). At dimension six~\cite{Grzadkowski:2010}, electron chirality is broken by the electron Yukawa operator, the electron
dipoles, and $O_{le}$ with crossed flavor indices, which gives the chiral scalar term $C_S$ through the
Fierz identity given above. The scalar operator gives a large $W$, growing with energy (Figure~\ref{fig:bsmbudget}a,b), while at fixed angle $W$ vanishes in the SM and for every
chirality-conserving operator. Since the unpolarized and the longitudinally polarized rates change only at $\mathcal O(|C_S|^2/\Lambda^4)$, the order of dimension-eight interference, while
$W$ changes at $\mathcal O(|C_S|/\Lambda^2)$, $W$ measures $|C_{le}^{e\tau\tau e}|$ at first order in $\Lambda^{-2}$. Notice that with a transversely
polarized beam the rate acquires a term linear in a chirality-flipping coupling~\cite{Hikasa:1985qi,Ananthanarayan:2003wi}, which is, however,
suppressed by $\tilde m$ when the $\tau$ spins are summed over, since the scalar term produces $\tau$ pairs of equal helicities. Operators that flip only the
$\tau$ chirality, the $\tau$ dipoles, leave the beam a qubit and give $\mathcal B-1=\mathcal C_{e,\tau^+}^2\ge0$, and $\Delta\mathcal B$ contains a term linear in $C$, from the interference with the nonzero SM value, so that it can have either sign and only its modulus is shown
(Figure~\ref{fig:bsmbudget}c), while chirality-conserving operators move the state on the sphere $\mathcal B=1$. When the electron and $\tau$
couplings are equal, $M$ is symmetric and the beam-side and $\tau$-side reduced states coincide, $\mathcal C=A_{TT}$ and
$|\vec B|=|A_{LR}|$, so that the $\tau$-pair concurrence can be read from beam asymmetries alone. This $e\leftrightarrow\tau$ symmetry is
broken linearly by $\tau$-specific shifts of the $Z$ boson couplings and by $C_{le}^{ee\tau\tau}\neq C_{le}^{\tau\tau ee}$
(Figure~\ref{fig:bsmbudget}d). Parity violation opens the third share without breaking the rule, and CP, which enforces $\vec B^-=\vec B^+$, is
broken linearly by the $\tau$ electric dipoles (Figure~\ref{fig:bsmbudget}e). The coefficient $\mathrm{Im}\,C_S$ enters the unpolarized quantities only through
$|C_S|$, but becomes linearly visible with a single transversely polarized beam, as a CP-odd normal polarization (Figure~\ref{fig:bsmbudget}f).

\section{Comparison with previous work}
\label{sec:ccr}

We now compare our results with the studies of entanglement in scattering recalled in Section~\ref{sec:intro}. In
$e^+e^-\to\tau^+\tau^-$ input and output are different particles, the map is not unitary, and the Choi matrix is the natural object. It distinguishes two
notions of entanglement generation, the memory that the output keeps of the input, quantified by $\mathcal N_{\rm in|out}$,
and the entanglement of the produced pair, quantified by $\mathcal C$. The sum rule~\eqref{eq:rule} trades one against the other, with the $\tau$ polarization as
a third share. The maximally entangled configuration of Refs.~\cite{CerveraLierta:2017,Fedida:2023} is the Bell-factory end, where the process
keeps no memory of its input. Notice that maximal entanglement by itself does not constrain the couplings: for a given beam helicity $X$ and $\beta\to1$, the pair is
maximally entangled at the angle where $(1-c_\Theta)|a_R^+|=(1+c_\Theta)|a_R^-|$ for $X=R$ and $(1+c_\Theta)|a_L^+|=(1-c_\Theta)|a_L^-|$ for $X=L$, which exists for any vector and axial couplings with
$a_X^\pm\neq0$, and lies at $\cos\Theta=\pm0.075$ for the two helicities at the $Z$ pole and at $\cos\Theta\simeq-0.4$ at 240~GeV.
Requiring the maximum at $\Theta=\pi/2$ for both helicities, as in Ref.~\cite{CerveraLierta:2017}, amounts instead to
$|a_X^+|=|a_X^-|$, which for $Z$ boson exchange means switching off either the vector or the axial coupling of the final fermion. For
charged leptons the vector coupling vanishes at $s_W^2=\frac14$, which is close to the measured value only because this coupling is
accidentally small: for up- and down-type quarks the same condition gives $s_W^2=\frac38$ and $\frac34$. Compared with previous work, the complementarity relation applies to the process for all beam states at once
rather than to one of its outputs, and one of its terms has no counterpart as the entanglement of any output state. It holds exactly with the $\tau$ mass and beyond
QED, for the electroweak process and any chirality-conserving new physics, under explicit conditions. Its terms are expressed through
polarized-rate asymmetries, Eq.~\eqref{eq:factor}, and its violation identifies the symmetries broken by new interactions (Table~\ref{tab:sym}),
in analogy with the relation between minimal entangling power and symmetry~\cite{Beane:2019,Low:2021}. The particle-cut negativity,
$\frac12+\mathcal C$ in QED, is the closest counterpart of the entangling power.

\section{Conclusions}
\label{sec:conclusions}

In this paper we have studied the entanglement of $e^+e^-\to\tau^+\tau^-$ as a property of the process rather than of its final state, by
treating the Choi matrix at fixed scattering angle as a pure state of the beam and of the $\tau$ spins. We summarize here the main results.

At fixed angle the entanglement of the process is organized by an exact sum rule,
$(2\mathcal N_{\rm in|out})^2+\mathcal C^2+|\vec B|^2=1+\mathcal C_{e,\tau^+}^2$, a complete complementarity relation applied to the process
rather than to one of its outputs. It follows from three-qubit monogamy whenever the electron chirality is conserved, reduces to
$(2\mathcal N_{\rm in|out})^2+\mathcal C^2=1$ in QED, and in the SM its right-hand side differs from one only by small corrections from the $\tau$ mass: the more the dynamics
entangles the $\tau$ pair, the less the output remembers the beam helicity.

The input--output entanglement is the distinguishability of the two beam helicities through the $\tau$ pairs they produce,
$(2\mathcal N_{\rm in|out})^2=1-A_{LR}^2-A_{TT}^2$. Hence it is fixed by two asymmetries of the polarized rate, and it coincides with the
mixedness of the $\tau$ pair produced by unpolarized beams. The process interpolates between two regimes: in the forward and
backward directions, and at threshold, it copies the beam qubit onto the $\tau$ pair, which inherits the coherence of the beams as
entanglement only if they are transversely polarized, whereas at $\Theta=\pi/2$ and high energy it produces a maximally entangled pair and
keeps no memory of its input. With the $Z$ boson, parity violation moves part of the budget to a third share, the polarization of the $\tau$ leptons.

Averaging over the angle turns the Choi matrix into a fictitious state and can only lower the budget, by $\Delta^2/[3(1+\cos^2\Theta_0)^2]$
in QED for a narrow bin of width $\Delta$. The averaged map stays nearly pure only at the chiral zeros, the energies at which one of the
two angular structures of the amplitude disappears.

Each symmetry of the process leaves its own imprint on the Choi matrix, and the violation of the rule identifies the vertex at which new
interactions break chirality. At fixed angle the witness $W$ vanishes in the SM and for every operator that conserves the electron
chirality, and it measures the coefficient of the scalar operator $O_{le}^{e\tau\tau e}$ at first order in $1/\Lambda^2$, although the unpolarized rates change only at
$1/\Lambda^4$. The dipoles of the $\tau$ lepton, instead, leave the beam a qubit and shift the budget, with a term linear in their coefficient.

As a caveat, these results hold at tree level and for an ideal reconstruction of the Choi matrix in narrow bins of the scattering angle.
Beyond this approximation the witness keeps a small SM value: the chirality-flipping amplitudes of the SM are suppressed by $m_e/\sqrt s$,
or by the electron Yukawa coupling for the exchange of the Higgs boson, and give $W$ of the same order, below $10^{-3}$ at the energies
considered. Radiation that escapes detection turns the fixed-angle Choi matrix into a mixture, which by the convexity argument used for the
binning can only lower $W$ as long as it conserves the beam chirality, whereas the helicity-flip collinear radiation~\cite{Falk:1993tf}
populates the other input states incoherently and contributes only linearly in its rate, of relative order $\alpha/\pi$.
A direct measurement of the input--output entanglement requires the coherence blocks of the Choi matrix, and hence transversely polarized
beams, whereas the diagonal blocks require longitudinal polarization. At the electron--positron Future Circular Collider~\cite{FCCee:CDR} the transverse polarization foreseen for
the beam-energy calibration at the $Z$ pole and at the $W$-pair threshold is built up on non-colliding bunches, and the polarization of the
colliding beams is not part of the baseline design~\cite{FCCee:EPOL}. A linear collider, where both beams are longitudinally polarized and
spin rotators can turn the polarization into the transverse plane~\cite{Moortgat-Pick:2005jsx}, gives instead access, in principle, to all the
terms of the rule, and a realistic study must establish with what precision. We leave to future work the study of the precision that a realistic experiment
can reach on the budget and on the witness, with the detector response, initial-state radiation and backgrounds included. Notice that the
derivation uses only the chirality conservation of the electron current and the purity of the Choi matrix at fixed angle, so that the rule
applies unchanged to the $s$-channel production of any other pair of spin-$\frac12$ fermions, for instance $e^+e^-\to\mu^+\mu^-$ and
$e^+e^-\to t\bar t$.


\section*{Acknowledgments}
This work was supported by the Estonian Research Council grants TARISTU24-TK10, PRG1884, and by the CoE TK 202 ``Foundations of the Universe''. The authors wish to thank Marco Fabbrichesi for useful conversations. 


\bibliographystyle{JHEP}
\bibliography{bib}

\end{document}